\IfFileExists{revtex4-2.cls}{\documentclass[aps,prx,reprint,superscriptaddress,amsmath,amssymb,floatfix]{revtex4-2}}{\documentclass[aps,pra,reprint,superscriptaddress,amsmath,amssymb,floatfix]{revtex4-1}}
\usepackage{graphicx,bm}
\usepackage[colorlinks=true,citecolor=blue,linkcolor=blue,urlcolor=blue]{hyperref}
\makeatletter
\AtBeginDocument{%
  \def\bibsection{%
    \par
    \begingroup
      \baselineskip26\p@
      \bib@device{\hsize}{72\p@}%
    \endgroup
    \nobreak\@nobreaktrue
    \addvspace{19\p@}%
  }%
}
\makeatother

\newcommand{\artwork}[2]{\IfFileExists{figures/figure#1.pdf}{\includegraphics[width=#2]{figures/figure#1.pdf}}{\textit{Figure #1 artwork is supplied in the project folder.}}}
\begin{document}
\title{Geometric Doppler Shift in Laser-Dressed Thermal Atoms}
\author{Jianhao Dai}\thanks{These authors contributed equally to this work.}
\affiliation{Zhejiang Key Laboratory of Micro-Nano Quantum Chips and Quantum Control, School of Physics, and State Key Laboratory for Extreme Photonics and Instrumentation, Zhejiang University, Hangzhou 310027, Zhejiang Province, China}
\author{Chenhao Wang}\thanks{These authors contributed equally to this work.}
\affiliation{Zhejiang Key Laboratory of Micro-Nano Quantum Chips and Quantum Control, School of Physics, and State Key Laboratory for Extreme Photonics and Instrumentation, Zhejiang University, Hangzhou 310027, Zhejiang Province, China}
\author{Jiefei Wang}\thanks{These authors contributed equally to this work.}
\affiliation{Zhejiang Key Laboratory of Micro-Nano Quantum Chips and Quantum Control, School of Physics, and State Key Laboratory for Extreme Photonics and Instrumentation, Zhejiang University, Hangzhou 310027, Zhejiang Province, China}
\affiliation{College of Optical Science and Engineering, Zhejiang University, Hangzhou 310027, Zhejiang Province, China}
\author{Yuelin Wang}\affiliation{College of Physics, Jilin University, Changchun 130012, Jilin Province, China}
\author{Aijun Li}\affiliation{College of Physics, Jilin University, Changchun 130012, Jilin Province, China}
\author{Han Cai}\affiliation{College of Optical Science and Engineering, Zhejiang University, Hangzhou 310027, Zhejiang Province, China}
\author{Xingqi Xu}\email{xuxingqi@zju.edu.cn}
\affiliation{Zhejiang Key Laboratory of Micro-Nano Quantum Chips and Quantum Control, School of Physics, and State Key Laboratory for Extreme Photonics and Instrumentation, Zhejiang University, Hangzhou 310027, Zhejiang Province, China}
\author{Da-Wei Wang}\email{dwwang@zju.edu.cn}
\affiliation{Zhejiang Key Laboratory of Micro-Nano Quantum Chips and Quantum Control, School of Physics, and State Key Laboratory for Extreme Photonics and Instrumentation, Zhejiang University, Hangzhou 310027, Zhejiang Province, China}
\affiliation{Hefei National Laboratory, Hefei 230088, Anhui Province, China}
\begin{abstract}
Synthetic gauge potentials reshape atomic motion at the photon recoil scale in ultracold gases. In thermal vapors, where atomic velocities exceed the recoil velocity by four to five orders of magnitude, their mechanical effects become negligible. Here we show that the same gauge potentials manifest instead as a geometric Doppler shift (GDS) in optical spectroscopy, with the dressed-state Berry connection determining the velocity dependence of the resonance frequency. Using velocity-scanning tomography in a $^{87}$Rb vapor, we resolve the velocity-dependent Berry connections of two spin-$1/2$ dressed branches. By extending the dressing to a symmetric spin-$1$ manifold, we engineer a branch whose constant Berry connection enables complete cancellation of the conventional Doppler shift across the thermal velocity distribution, yielding a Doppler-free absorption resonance. Reversing the probe direction converts Doppler compensation into enhanced broadening, enabling optical isolation and direction-dependent slow- and fast-light responses. Our results bridge recoil-scale quantum geometry and Doppler-scale spectroscopy, establishing a geometric framework for controlling light propagation in thermal atomic media.
\end{abstract}
\maketitle
\section{Introduction}
Synthetic gauge fields provide a route to controlling neutral atoms through laser--atom coupling~\cite{Dalibard2011,Goldman2014,Dum1996,Sun1990,Tian1995,Ruseckas2005}. In ultracold gases, position-dependent dressed internal states encode Berry connections \cite{Berry1984} that act as vector potentials for the atomic center-of-mass motion. This makes cold atoms an ideal platform for simulating the geometric properties of electronic bands, where Berry curvature underlies anomalous transport and topological responses~\cite{Xiao2010,Hasan2010}. Raman dressing shifts the spin-resolved atomic dispersions through photon recoil and hybridizes them into spin--orbit-coupled energy bands~\cite{Lin2011,Galitski2013}. The resulting band gaps and spin textures have been resolved through momentum-dependent dynamics and spin-injection spectroscopy~\cite{Wang2012,Cheuk2012}, with subsequent extensions to higher dimensions~\cite{Huang2016,Wu2016,Wang2021}. The characteristic energy scale in this regime is the recoil energy $E_r=\hbar^2k^2/(2M)$, where $M$ is the atomic mass and $k$ is the effective coupling wave number.

The opposite regime, in which atomic momenta far exceed the photon recoil momentum, is naturally realized in thermal atomic vapors. At room temperature, the most probable speed of $^{87}$Rb atoms is approximately $2.4\times10^2~\mathrm{m\,s^{-1}}$, about $4\times10^4$ times the recoil velocity $\hbar k/M$ on the D$_1$ line. The corresponding kinetic energy exceeds the recoil energy by roughly nine orders of magnitude. In this regime, light-induced gauge potentials negligibly perturb the atomic trajectories, and thermal averaging obscures recoil-scale band features. Nevertheless, moving atoms still sample the spatial phases of the dressing fields and acquire geometric phases. This raises a fundamental question: can the geometry of laser-dressed states manifest itself through the internal response of thermal atoms even when its mechanical effects are no longer resolved?

This question is particularly relevant to atomic spectroscopy and quantum optics, where thermal vapors are widely employed for electromagnetically induced transparency (EIT), slow light, optical storage, and coherent-population-trapping resonances~\cite{Fleischhauer2005,Kash1999,Arimondo1996}, while Doppler broadening often masks narrow spectral features~\cite{Lahad2019,Zhang2024}. Laser dressing, however, can fundamentally reshape the Doppler response. Cohen-Tannoudji and coworkers proposed and demonstrated Doppler compensation through velocity-dependent light shifts~\cite{CohenTannoudji1978,Reynaud1979,Reynaud1982}. Subsequent studies revealed sub-Doppler resonances arising from Autler--Townes linewidth redistribution, interacting dark resonances, and auxiliary-field dressing~\cite{Vemuri1996,Zhu1996,Delsart1978,Ye2002,Bason2009,Lukin1999,Yelin2003,Goren2004,Sharypov2009,Yavuz2013}. Although these phenomena have been extensively investigated from a spectroscopic perspective, their connection to the geometric gauge potentials familiar from ultracold atomic physics has remained largely unexplored.

\begin{figure*}[!tbp]
\centering
\includegraphics[width=1\linewidth]{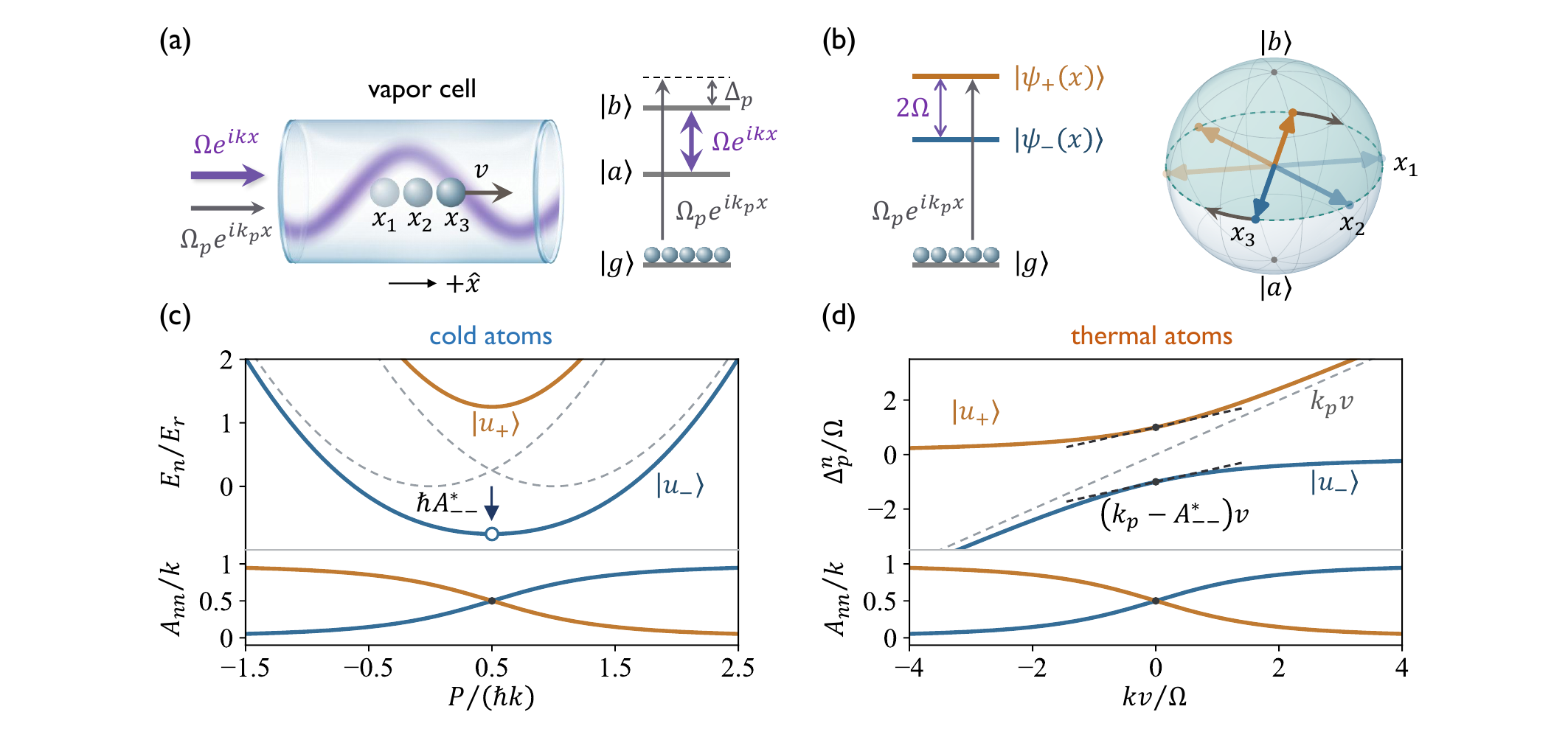}
\caption{\textbf{Geometric gauge potentials in laser-dressed cold and thermal atoms.}
(a) An atom moving with velocity $v$ through a plane-wave coupling field that resonantly drives the $|a\rangle\leftrightarrow|b\rangle$ transition with a spatially dependent coupling $\Omega e^{ikx}$. A weak probe with wave number $k_p$ interrogates the $|g\rangle\leftrightarrow|b\rangle$ transition. (b) Probe transitions in the dressed-state basis $|\psi_+(x)\rangle$ {(orange) and $|\psi_-(x)\rangle$ (purple)}, whose Bloch vectors rotate along the equator of the Bloch sphere as the atom moves through the optical field. The Bloch sphere illustrates their orientations at the three positions marked in (a). Orange and blue denote the upper and lower dressed branches, respectively. (c) Dispersions of $|u_+(P)\rangle$ (orange) and $|u_-(P)\rangle$ (purple) (top panel) and the corresponding normalized Berry connection $A_{nn}/k=|\langle a|u_n\rangle|^2$ (bottom panel) as functions of the canonical momentum $P$ in the recoil-scale regime, with $\hbar\Omega=E_r$. Gray dashed curves indicate the bare-state dispersions. The synthetic vector potential $\hbar A_{--}^*$ determines the position of the lower-band minimum. (d) Velocity-dependent probe resonances for $|u_+(v)\rangle$ (orange) and $|u_-(v)\rangle$ (purple) (top panel) and their normalized slopes $A_{nn}/k=1-d\Delta_{p}^{n}/d(kv)$ (bottom panel) in the thermal regime for a co-propagating probe with $k_p=k$. The gray dashed line represents the conventional Doppler shift, while the black dashed tangents indicate the geometrically modified Doppler slopes at $v=0$. The same Berry connection $A_{--}^*=k/2$ that determines the momentum offset of the lower-band minimum in (c) reduces the resonance slope to $k_p-A_{--}^*$ in (d), illustrating the common geometric origin of synthetic vector potentials in cold atoms and the GDS in thermal atoms.}
\label{fig:concept}
\end{figure*}

Here we establish this connection by showing that the same dressed-state Berry connection manifests through different observables in the recoil-scale and high-momentum regimes (Fig.~\ref{fig:concept}). In cold atoms, it modifies the dressed-band dispersion and governs the center-of-mass motion. In thermal atoms, it instead determines the velocity dependence of the dressed-state resonance frequencies, giving rise to what we term the geometric Doppler shift (GDS). With the probe transition providing a phase reference, the Berry connection can be directly extracted from the slopes of velocity-resolved resonances. The GDS can reinforce or compensate the conventional Doppler shift, providing a geometric framework for Doppler engineering and optical nonreciprocity. To resolve this geometric contribution, we employ velocity-scanning tomography (VST)~\cite{Wang2024}, a technique developed for room-temperature quantum simulation with superradiance lattices~\cite{Wang2015,Cai2019,Xu2022,Mao2022,Liu2025,Dai2025,Mao2026,Zhang2026,Zhang2025}.

After establishing the theoretical connection between synthetic gauge potentials and the GDS in Sec.~\ref{sec:gds}, we experimentally resolve the velocity-dependent Berry connections of the two dressed branches of an effective spin-$1/2$ manifold in Sec.~\ref{sec:spin-half}. We then extend the dressing to a symmetric spin-$1$ manifold in Sec.~\ref{sec:spin-one}, where the middle branch possesses a constant Berry connection despite its velocity-dependent internal composition. This intrinsic geometric property enables complete Doppler compensation across the thermal velocity distribution. Reversing the probe direction converts Doppler compensation into enhanced broadening, giving rise to pronounced optical nonreciprocity. In Sec.~\ref{sec:nonreciprocity}, we demonstrate the resulting enhancement of optical isolation and the contrasting slow- and fast-light responses associated with the two spin configurations. Together, these results establish optical spectroscopy as a means of accessing and engineering synthetic gauge potentials in the high-momentum regime of thermal atoms.

\section{The geometry of laser-dressed atoms: from ultracold to thermal}
\label{sec:gds}
\subsection{Geometric Doppler shift}

Coherent laser coupling establishes a local dressed-state basis for an atom moving through spatially varying optical fields. For plane-wave coupling fields, the coupling amplitudes are spatially uniform, while the relative phases of the bare-state components are governed by the local optical phases. Choosing $x$ along the direction of spatial phase variation, we consider an internal Hamiltonian whose spatial dependence can be expressed through a unitary transformation,
\begin{equation}
H_{\mathrm{int}}(x)=U(x)H_{\mathrm{int}}(0)U^\dagger(x),\qquad U(x)=e^{-iKx}.
\label{eq:gds-spatial}
\end{equation}
Here, $K=\sum_\alpha\kappa_\alpha|\alpha\rangle\langle\alpha|$ is a diagonal operator in the bare-state basis, such that $U(x)$ imprints a spatial phase factor $e^{-i\kappa_\alpha x}$ on each bare state $|\alpha\rangle$. The differences $\kappa_\alpha-\kappa_\beta$ are determined by the wave vectors of the coupling fields connecting the corresponding bare states, whereas a common shift of all $\kappa_\alpha$ constitutes a gauge freedom that can be fixed by the probe configuration. Consequently, the $n$th eigenstate $|\psi_n(0)\rangle$ of $H_{\mathrm{int}}(0)$ with eigenfrequency $\omega_n$ is mapped onto a position-dependent dressed state $|\psi_n(x)\rangle=U(x)|\psi_n(0)\rangle$ of $H_{\mathrm{int}}(x)$ with the same eigenenergy.

The spatial dependence of the dressed states couples atomic motion to the internal degrees of freedom, giving rise to an effective spin--orbit coupling. Figure~\ref{fig:concept}(a) illustrates this mechanism in a minimal two-level system, where a plane-wave laser field resonantly couples $|a\rangle$ and $|b\rangle$ with a uniform coupling strength $\Omega$ and a spatial phase $e^{ikx}$. To measure the dressed-state resonance frequencies, we introduce a weak probe field with wave number $k_p$ that drives the $|g\rangle\leftrightarrow|b\rangle$ transition, with the interaction Hamiltonian
\begin{equation}
H_p=\hbar\Omega_p e^{ik_px}|b\rangle\langle g|+\mathrm{h.c.}
\end{equation}
The transition matrix element between $|g\rangle$ and the dressed state $|\psi_n(x)\rangle$ is proportional to $e^{ik_px}\langle\psi_n(x)|b\rangle$. The probe transition thus provides a natural phase reference for the dressed states. We accordingly choose the gauge $\kappa_b=0$, such that the overlap $\langle\psi_n(x)|b\rangle$ is independent of position, while the $|a\rangle$ component carries the spatial phase $e^{-ikx}$. For resonant coupling, the two dressed states contain equal populations of $|a\rangle$ and $|b\rangle$ and are represented by antipodal points on the equator of the Bloch sphere [Fig.~\ref{fig:concept}(b)].

As the atom moves along $+\hat{x}$ and adiabatically follows either dressed state, the spatial variation of the optical phase drives the corresponding Bloch vector to rotate around the equator. After traversing one wavelength $\lambda=2\pi/k$, the relative phase between the two bare-state components changes by $-2\pi$, completing a closed trajectory on the Bloch sphere. This trajectory encloses a solid angle of $2\pi$, giving rise to a geometric phase $\gamma=\pi$ in the chosen gauge. For an atom moving with velocity $v$, the traversal time is $T=\lambda/v$. The geometric phase accumulated during this motion adds to the dynamical phase and manifests as an effective frequency shift,
\begin{equation}
\delta=-\frac{\gamma}{T}=-\frac{kv}{2}.
\label{gds}
\end{equation}
Since this frequency shift is proportional to the atomic velocity, it constitutes a geometric contribution to the Doppler shift of the probe resonance, which we term the GDS.

More generally, an atom adiabatically following the $n$th dressed branch accumulates a geometric phase $\gamma_n=\int A_{nn}(x)\,dx$, where $A_{nn}(x)$ is the diagonal Berry connection. For the plane-wave dressing described by Eq.~\eqref{eq:gds-spatial}, the Berry connection is spatially uniform and can be expressed as
\begin{equation}
\begin{aligned}
A_{nn}
&=i\langle\psi_n(x)|\partial_x\psi_n(x)\rangle\\
&=\langle\psi_n(0)|K|\psi_n(0)\rangle\\
&=\sum_\alpha\kappa_\alpha|\langle\alpha|\psi_n(0)\rangle|^2.
\end{aligned}
\label{eq:gds-local-connection}
\end{equation}
The Berry connection is therefore given by the population-weighted average of the spatial phase gradients of the bare-state components. Atomic motion also induces transitions between different dressed states through the off-diagonal Berry connections $A_{mn}=i\langle\psi_m(x)|\partial_x\psi_n(x)\rangle$. When the dressed-state frequency separations satisfy $|\omega_m-\omega_n|\gg|A_{mn}v|$ for $m\neq n$, these motion-induced transitions can be neglected, and the atom adiabatically follows a single dressed branch. In this regime, the GDS is determined by the rate of geometric phase accumulation,
\begin{equation}
\delta_n=-\frac{d\gamma_n}{dt}=-A_{nn}v.
\label{delta0}
\end{equation}
For the resonantly dressed two-level system discussed above, the equal bare-state populations yield $A_{nn}=k/2$, recovering the GDS in Eq.~\eqref{gds}. Equation~\eqref{delta0} thus establishes a direct connection between the geometry of laser-dressed states and the Doppler response of moving atoms.

\subsection{Synthetic vector potential}

For a freely moving atom, the spatial phase gradients encoded in $K$ also determine the recoil-momentum offsets of the bare-state components, thereby coupling the internal-state geometry to the atomic center-of-mass motion. Under the transformation in Eq.~\eqref{eq:gds-spatial}, a bare-state component $|\alpha\rangle$ with canonical momentum $P$ in the transformed basis carries a mechanical momentum $P-\hbar\kappa_\alpha$. Retaining the component-dependent kinetic energies, we obtain the full Hamiltonian in the phase-transformed bare-state basis,
\begin{equation}
\mathcal H(P)=\frac{(PI-\hbar K)^2}{2M}+\hbar H_{\mathrm{int}}(0),
\label{eq:gds-full}
\end{equation}
where $I$ is the identity matrix. The kinetic-energy difference between coupled bare states varies linearly with $P$, giving rise to a momentum-dependent effective detuning and consequently a momentum-dependent internal-state composition of the dressed bands, as in Raman spin--orbit coupling~\cite{Lin2011}. For resonant two-state dressing in the weak-coupling regime, appreciable hybridization occurs only near the crossing of the bare-state dispersions, and the lower dressed band retains a double-minimum structure \cite{Lin2011,Galitski2013,Wang2012,Cheuk2012}.

To establish a direct connection with synthetic gauge fields in ultracold atoms, we consider the strong-coupling regime, where the internal dressed-state energy separations are much larger than the relevant kinetic-energy differences between the bare-state components. The eigenstates of $H_{\mathrm{int}}(0)$ then provide a suitable basis for describing the dressed-band dynamics. Neglecting motion-induced transitions between different dressed branches, we project the full Hamiltonian onto the $n$th dressed state,
\begin{equation}
\begin{aligned}
H_n(P)
&=\langle\psi_n(0)|\mathcal H(P)|\psi_n(0)\rangle\\
&=\frac{(P-\hbar A_{nn})^2}{2M}
+\hbar\omega_n+W_n,
\end{aligned}
\label{Hp}
\end{equation}
where $\omega_n$ is the internal dressed-state eigenfrequency and
\begin{equation}
W_n=\frac{\hbar^2}{2M}\sum_{m\ne n}|A_{mn}|^2
\end{equation}
is the geometric scalar potential. The spatial geometry of the dressed state thus manifests in the center-of-mass Hamiltonian as a synthetic vector potential $\hbar A_{nn}$, which shifts the minimum of the dressed-band dispersion, together with a geometric scalar potential arising from the off-diagonal Berry connections.

The connection between the synthetic vector potential and the GDS becomes evident upon expanding the kinetic-energy term in Eq.~\eqref{Hp}. The momentum-dependent geometric contribution to the dressed-state energy is
\begin{equation}
-\frac{\hbar P A_{nn}}{M}\simeq-\hbar A_{nn}v,
\end{equation}
where we have used $P\simeq Mv$ in the high-momentum limit, $|P|\gg\hbar|A_{nn}|$. This contribution reproduces precisely the GDS in Eq.~\eqref{delta0}. Thus, the synthetic vector potential that shifts the dressed-band dispersion and reshapes atomic motion in the recoil-scale regime manifests instead as a velocity-dependent frequency shift in the high-momentum regime. The GDS and the synthetic vector potential therefore represent two manifestations of the same dressed-state geometry, accessed through optical spectroscopy and center-of-mass dynamics, respectively.

\subsection{Velocity dependence of the Berry connection}

More generally, the component-dependent kinetic energies modify the internal composition of the dressed states, making their eigenstates dependent on the canonical momentum $P$. We denote the eigenstates and eigenenergies of the full Hamiltonian $\mathcal H(P)$ by $|u_n(P)\rangle$ and $E_n(P)$, respectively, to distinguish them from those of the internal Hamiltonian $H_{\mathrm{int}}(0)$. According to the Hellmann--Feynman theorem, the group velocity of a cold-atom wave packet centered at momentum $P$ is given by
\begin{equation}
\frac{dE_n}{dP}=\frac{P-\hbar A_{nn}(P)}{M},
\quad
A_{nn}(P)=\sum_\alpha\kappa_\alpha
|\langle\alpha|u_n(P)\rangle|^2.
\label{eq:gds-group}
\end{equation}
The Berry connection thus modifies the atomic group velocity from its bare value $P/M$. The lower panel of Fig.~\ref{fig:concept}(c) shows the normalized Berry connection $A_{nn}(P)/k$ for each dressed band. For the two-level system with $\kappa_a=k$ and $\kappa_b=0$, the Berry connection is directly determined by the population of $|a\rangle$, i.e., $A_{nn}(P)=k|\langle a|u_n(P)\rangle|^2$. In particular, for the resonantly dressed lower band in the strong-coupling regime, the two bare-state components have equal populations at the band minimum, where the group velocity vanishes at $P^*=\hbar A_{--}(P^*)=\hbar k/2$. In contrast to the projected Hamiltonian in Eq.~\eqref{Hp}, the Berry connection now varies with the canonical momentum. In the recoil-scale regime, the geometric momentum shift $\hbar A_{nn}(P)$ is comparable to $P$ itself and can therefore substantially reshape the atomic dispersion and motion.

In a thermal vapor, by contrast, the typical atomic momentum $Mv$ far exceeds the photon recoil momentum $\hbar k$, rendering the geometric momentum shift negligible compared with the atomic momentum. Nevertheless, the same gauge potential produces a significant contribution to the dressed-state energy through the cross term between the atomic momentum and the optical phase gradients. Subtracting the common kinetic energy $E_P=P^2/(2M)$ from Eq.~\eqref{eq:gds-full}, we obtain the effective internal Hamiltonian in frequency units,
\begin{equation}
H_v\equiv\frac{\mathcal H(P)-E_PI}{\hbar}
\simeq H_{\mathrm{int}}(0)-vK.
\label{eq:gds-thermal}
\end{equation}
Here, we have used $P\simeq Mv$ and neglected the quadratic term $\hbar K^2/(2M)$, whose characteristic frequency scale is set by the recoil frequency $E_r/\hbar=\hbar k^2/(2M)$, typically much smaller than the spectroscopic resolution in thermal atomic vapors.

The same kinetic-energy differences that govern the momentum-dependent hybridization of bare states in cold-atom bands now enter the internal Hamiltonian through the term $-vK$. Each bare state $|\alpha\rangle$ acquires a frequency shift $-v\kappa_\alpha$, giving rise to velocity-dependent relative detunings and hence velocity-dependent dressed-state compositions. Diagonalizing $H_v$ for each velocity class yields the eigenfrequency $\varepsilon_n(v)$ and the corresponding eigenstate $|u_n(v)\rangle$. Since $\partial_vH_v=-K$, the Hellmann--Feynman theorem gives
\begin{equation}
\frac{d\varepsilon_n}{dv}=-A_{nn}(v),
\label{eq:gds-frequency-slope}
\end{equation}
where
\begin{equation}
\begin{aligned}
A_{nn}(v)
&=\langle u_n(v)|K|u_n(v)\rangle\\
&=\sum_\alpha\kappa_\alpha
|\langle\alpha|u_n(v)\rangle|^2.
\end{aligned}
\end{equation}
This Berry connection has the same population-weighted form as $A_{nn}(P)$ in Eq.~\eqref{eq:gds-group}. Remarkably, the Berry connection that determines the group velocity of a cold-atom wave packet through the momentum derivative of its band energy now determines the velocity derivative of the dressed-state eigenfrequency in a thermal vapor. This correspondence is illustrated by comparing the lower panels of Figs.~\ref{fig:concept}(c) and \ref{fig:concept}(d).

Integrating Eq.~\eqref{eq:gds-frequency-slope} over velocity gives the geometric frequency shift between two velocity classes,
\begin{equation}
\varepsilon_n(v)-\varepsilon_n(v_0)
=-\int_{v_0}^{v}A_{nn}(u)\,du.
\label{eq:gds-finite-shift}
\end{equation}
This expression generalizes Eq.~\eqref{delta0} to arbitrary atomic velocities within the recoil-neglected regime, accounting for the velocity dependence of the dressed-state geometry. When the Berry connection is independent of velocity, the integral reduces to $-A_{nn}(v-v_0)$, recovering the linear GDS. More generally, the Berry connection determines the local velocity sensitivity of the dressed-state resonance rather than its total frequency shift. This establishes a geometric framework for describing and engineering the Doppler response of laser-dressed thermal atoms.

\subsection{Spectroscopic signature of the Berry connection}

Equation~\eqref{eq:gds-frequency-slope} establishes a direct relation between the Berry connection and the velocity dependence of the dressed-state eigenfrequencies, providing a route to its spectroscopic measurement. To this end, we interrogate the dressed states with a weak probe field whose frequency detuning $\Delta_p$ is defined relative to the bare $|g\rangle\leftrightarrow|b\rangle$ transition [Fig.~\ref{fig:concept}(a)]. Taking into account the conventional Doppler shift $k_pv$, the resonance condition for the $n$th dressed state is given by (see Supplemental Material~\cite{SM})
\begin{equation}
\Delta_p^n(v)=k_pv+\varepsilon_n(v).
\label{eq:gds-probe}
\end{equation}
The local slope of the resonance line in the velocity-resolved spectrum is therefore
\begin{equation}
\frac{d\Delta_p^n}{dv}=k_p-A_{nn}(v).
\label{slope}
\end{equation}
Thus, by resolving the dressed-state resonances for different atomic velocity classes and subtracting the conventional Doppler contribution from their slopes, we can directly extract the Berry connections of individual dressed branches.

For the resonantly driven two-level system illustrated in Fig.~\ref{fig:concept}(d), both dressed states have equal bare-state populations at $v=0$, yielding $A_{nn}(0)=k/2$. In our experiment, $|a\rangle$ and $|g\rangle$ are two hyperfine ground states of Rb atoms, such that $k_p\approx k$ for co-propagating probe and coupling fields. Consequently, both dressed-state resonances exhibit approximately half the conventional Doppler slope at $v=0$ [black dashed tangents in Fig.~\ref{fig:concept}(d), top]. The dressed-state composition varies appreciably over a characteristic velocity interval $\delta v\sim\Omega/k$. As $v$ increases from zero, the population of $|a\rangle$ increases in the lower dressed branch and decreases in the upper branch. Since this population directly determines the normalized Berry connection $A_{nn}(v)/k$, the normalized resonance slope progressively approaches zero for the lower branch and unity for the upper branch [Fig.~\ref{fig:concept}(d), bottom]. The velocity-resolved resonance trajectories thus directly reflect the evolution of the dressed-state geometry with atomic velocity.

Although the Berry connection itself is gauge-dependent, the measured resonance slope is a gauge-invariant quantity. To make this explicit, we define the spatial phase gradient of the full probe transition matrix element, including the optical phase, as
\begin{equation}
q_{ng}=\partial_x\arg\left[\langle\psi_n(x;v)|H_p|\psi_g(x;v)\rangle\right],
\end{equation}
where $|\psi_n(x;v)\rangle=U(x)|u_n(v)\rangle$ and $|\psi_g(x;v)\rangle$ denote the spatially dependent final and initial internal states, respectively. The resonance slope can then be expressed in the gauge-invariant form
\begin{equation}
\frac{d\Delta_p^n}{dv}=q_{ng}-(A_{nn}-A_{gg}),
\end{equation}
where $A_{nn}$ and $A_{gg}$ are the corresponding Berry connections. Under a local gauge transformation of either state, the transition phase gradient $q_{ng}$ and the relative Berry connection $A_{nn}-A_{gg}$ change by the same amount, leaving their difference invariant. In the probe-referenced gauge adopted here, $q_{ng}=k_p$ and $A_{gg}=0$, recovering Eq.~\eqref{slope}. The probe transition therefore establishes a phase reference relative to which the dressed-state Berry connection can be spectroscopically determined.

Another important aspect of the gauge dependence concerns the choice of the bare state addressed by the probe field. As discussed above, it is convenient to choose a gauge in which the bare-state component directly coupled by the probe carries no spatial phase. Consider two probe configurations addressing different bare states $|\alpha\rangle$ and $|\alpha'\rangle$, respectively. Changing the phase reference from $|\alpha\rangle$ to $|\alpha'\rangle$ amounts to a gauge transformation
\begin{equation}
K'=K-(\kappa_{\alpha'}-\kappa_\alpha)I,
\end{equation}
which leaves the relative phase gradients between the bare-state components unchanged. The Berry connections in the two probe-referenced gauges therefore differ by
\begin{equation}
\begin{aligned}
A'_{nn}-A_{nn}
&=\langle u_n|(K'-K)|u_n\rangle\\
&=\kappa_\alpha-\kappa_{\alpha'}.
\end{aligned}
\label{eq:probe-gauge-difference}
\end{equation}
Remarkably, this difference is independent of both the dressed-state branch and the atomic velocity, being determined solely by the relative spatial phase gradient between the two bare states addressed by the probes.

For two probes with wave numbers $k_p$ and $k'_p$, the difference between their resonance slopes is consequently
\begin{equation}
\frac{d\Delta_p^{\prime n}}{dv}
-\frac{d\Delta_p^n}{dv}
=k'_p-k_p+\kappa_{\alpha'}-\kappa_\alpha.
\end{equation}
Thus, different probe configurations can reveal different geometric Doppler responses of the same dressed manifold without modifying its internal-state composition. In particular, a dressed branch that is Doppler-free for one probe configuration may become Doppler-broadened when a different bare-state component is addressed. The probe configuration therefore provides an additional degree of freedom for geometric Doppler engineering.

It is important to distinguish this physical change of the probe transition from a mere gauge transformation of the dressed states. While the latter cannot change any experimental observable, changing the bare state addressed by the probe modifies the physical transition matrix element and can consequently alter the measured Doppler response.


\section{Spin-1/2 manifold: branch-resolved geometry}
\label{sec:spin-half}
\subsection{Velocity-dependent dressed-state geometry}
We first examine the GDS in the minimal spin-$1/2$ system illustrated in Figs.~\ref{fig:concept}(a) and \ref{fig:concept}(b). For an atom moving with velocity $v$, the conventional Doppler shift of the coupling field modifies the atom-light detuning to $D(v)=\Delta+kv$, where $\Delta$ is the difference between the bare $|a\rangle\leftrightarrow|b\rangle$ transition frequency and the coupling-laser frequency. In the ordered basis $(|b\rangle,|a\rangle)$, the Hamiltonian in Eq.~\eqref{eq:gds-thermal} reduces to
\begin{equation}
H_v=\begin{pmatrix}
0&\Omega\\
\Omega&-D(v)
\end{pmatrix},
\label{eq:halfham}
\end{equation}
where $\Omega$ is the Rabi frequency of the coupling field. The laser coupling hybridizes the two bare states into two dressed branches with velocity-dependent eigenfrequencies
\begin{equation}
\varepsilon_\pm(v)=-\frac{D(v)}{2}\pm\frac{1}{2}\sqrt{D(v)^2+4\Omega^2}.
\label{eq:halfdisp}
\end{equation}

The coupling strength and effective detuning determine the orientation of the dressed states on the Bloch sphere, with
\begin{equation}
\cos\theta_v=\frac{D(v)}{\sqrt{D(v)^2+4\Omega^2}}.
\end{equation}
Their eigenstates are,
\begin{equation}
|u_+(v)\rangle=\cos\frac{\theta_v}{2}|b\rangle+\sin\frac{\theta_v}{2}|a\rangle,
\label{eq:half-upper-state}
\end{equation}
\begin{equation}
|u_-(v)\rangle=\sin\frac{\theta_v}{2}|b\rangle-\cos\frac{\theta_v}{2}|a\rangle.
\label{eq:half-lower-state}
\end{equation}
Restoring the spatial dependence of the dressed states through $|\psi_\pm(x;v)\rangle=U(x)|u_\pm(v)\rangle$ reveals that, as the atom moves through the optical field, the corresponding Bloch vectors trace circular trajectories around the polar axis at fixed polar angles $\theta_v$ {and $\pi-\theta_v$, respectively.} This generalizes the equatorial trajectories illustrated in Fig.~\ref{fig:concept}(b) to arbitrary latitudes on the Bloch sphere. The Berry connections associated with these trajectories are
\begin{equation}
A_{\pm\pm}(v)=\frac{k}{2}(1\mp\cos\theta_v).
\label{eq:halfconnection}
\end{equation}

Near $D=0$, both dressed-state Bloch vectors lie close to the equator, yielding $A_{\pm\pm}\simeq k/2$. For resonant dressing and small atomic velocities, the eigenfrequencies reduce to $\varepsilon_\pm(v)\simeq\pm\Omega-kv/2$, recovering the GDS illustrated in Fig.~\ref{fig:concept}(b).

Moving away from resonance tilts the two Bloch vectors toward opposite poles. Since $D(v)=\Delta+kv$, the dressed-state geometry can be controlled by either the atomic velocity or the coupling detuning. As $D$ increases, $A_{--}$ increases while $A_{++}$ decreases. Consequently, for a co-propagating probe, the resonance slope $k_p-A_{nn}$ decreases for the lower branch and increases for the upper branch, leading to progressively stronger Doppler compensation in the lower branch. In the limit $D\gg\Omega$, we have $A_{++}\to0$ and $A_{--}\to k$. The upper branch thus recovers the conventional Doppler response, whereas the lower branch approaches a Doppler-free resonance for $k_p=k$. The roles of the two branches are reversed in the opposite limit $D\ll-\Omega$. This geometric picture provides a natural interpretation of the detuning-dependent suppression of Doppler broadening reported in earlier sub-Doppler spectroscopy studies~\cite{Vemuri1996,Zhu1996}. 

\subsection{Experimental measurement of the geometric Doppler shift}
\begin{figure}[t]
\centering
\includegraphics[width=1\linewidth]{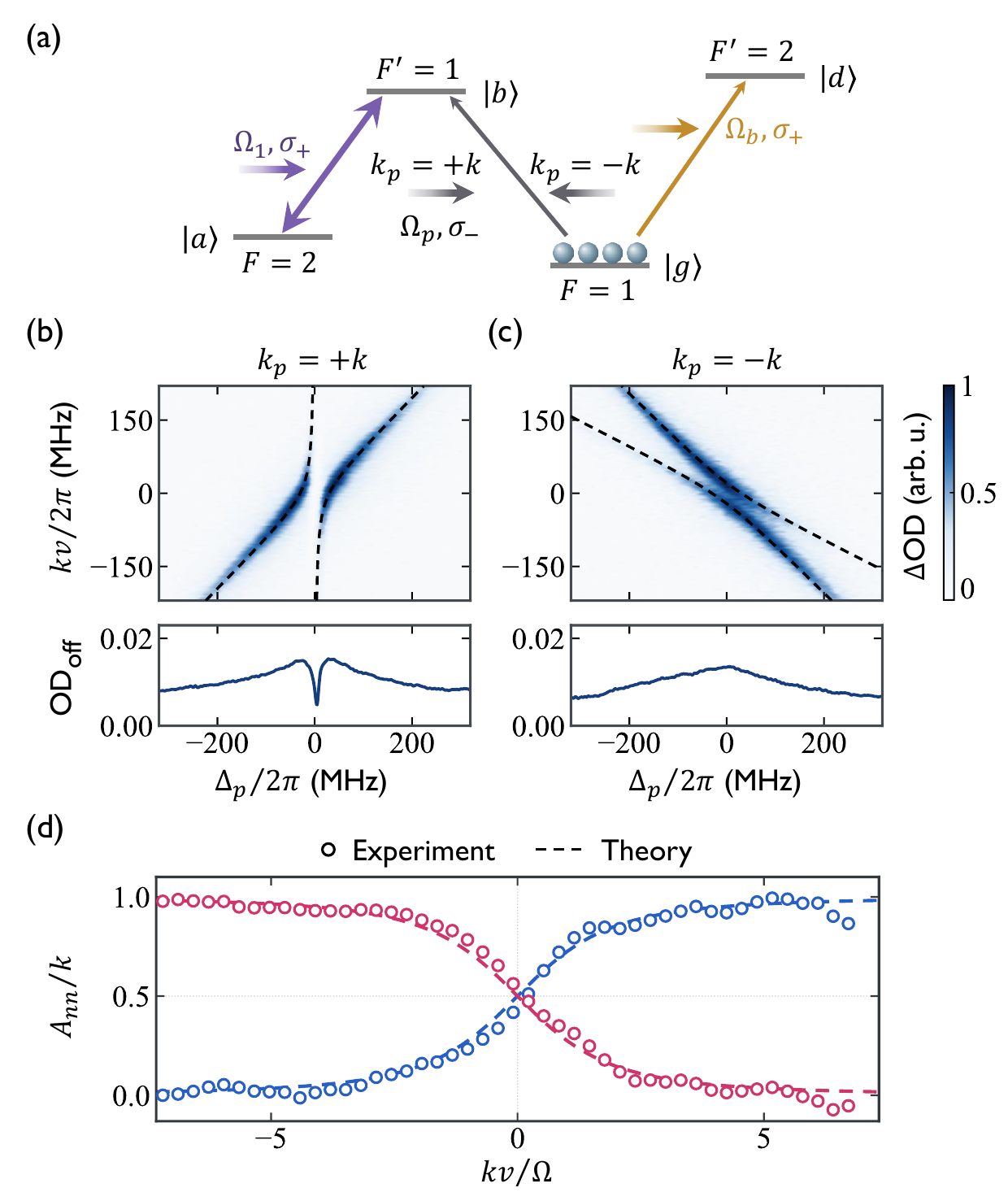}
\caption{\textbf{Geometric Doppler shifts in a thermal spin-1/2 system.}
(a) Experimental geometry and atomic level scheme. The coupling and probe fields drive the $|a\rangle\leftrightarrow|b\rangle$ and $|g\rangle\leftrightarrow|b\rangle$ transitions, respectively. A pump drives $|g\rangle\leftrightarrow|d\rangle$ for velocity-selective optical pumping. The arrows connecting the atomic levels represent the transitions driven by the coupling (purple), probe (gray), and pump (orange) fields, while the horizontal arrows indicate their respective propagation directions.
(b,c) Measured probe absorption for co-propagating ($k_p=k$) and counter-propagating ($k_p=-k$) probes, respectively. The upper panels show normalized velocity-resolved differential optical depth $\Delta\mathrm{OD}$, with black dashed curves marking the predicted dressed-state resonances. The lower panels show the ensemble OD$_\mathrm{off}$ when the pump field is off.
(d) Geometric contribution $A_{nn}(v)/k$ to the normalized resonance slope for the upper (pink) and lower (blue) branches. Open circles are extracted from the resonance slopes in (b) after subtracting the ordinary Doppler contribution. Dashed curves show the theoretical predictions. The Rabi frequencies are $\Omega=2\pi\times30$ MHz, $\Omega_p=2\pi\times 2.2$ MHz, and $\Omega_b=2\pi\times2.8$ MHz. The coupling detuning is $\Delta=0$, and the cell temperature is $45\,^\circ\mathrm{C}$.}
\label{fig:half}
\end{figure}

We measure the GDS in an effective spin-$1/2$ system realized using a $\Lambda$-type level configuration on the $^{87}$Rb D$_1$ line [Fig.~\ref{fig:half}(a)]. A $\sigma^+$-polarized coupling field drives the transition between $|a\rangle=|5S_{1/2},F=2\rangle$ and $|b\rangle=|5P_{1/2},F'=1\rangle$. A weak $\sigma^-$-polarized probe field drives the $|g\rangle=|5S_{1/2},F=1\rangle\leftrightarrow|b\rangle$ transition to resolve the dressed-state resonances. The polarization selection rules restrict the probe response to two $\Lambda$ systems involving the $m_F'=-1$ and $0$ sublevels of $|b\rangle$. In each system, the two states coupled by the dressing field form an effective spin-$1/2$ manifold (see Supplemental Material~\cite{SM}). The experiment is performed in a magnetically shielded 2.5-cm-long vapor cell containing rubidium of natural isotopic abundance, maintained at $45\,^\circ\mathrm{C}$ without an externally applied magnetic field.

We employ VST to resolve the absorption spectra of individual atomic velocity classes~\cite{Wang2024}. A $\sigma^+$-polarized pump field drives the transition from $|g\rangle$ to $|d\rangle=|5P_{1/2},F'=2\rangle$ with a Rabi frequency $\Omega_b$, selectively depleting the population of $|g\rangle$ within the velocity class resonant with the pump. The resulting change in probe absorption is measured through the differential optical depth $\Delta\mathrm{OD}=\mathrm{OD}_{\mathrm{off}}-\mathrm{OD}_{\mathrm{on}}$, where $\mathrm{OD}_{\mathrm{off}/\mathrm{on}}=-\ln T_{\mathrm{off}/\mathrm{on}}$ and $T_{\mathrm{off}/\mathrm{on}}$ is the probe transmission with the pump off or on. By scanning the pump frequency, we reconstruct the velocity-resolved absorption spectrum (see Supplemental Material~\cite{SM}).

Figures~\ref{fig:half}(b) and (c) show the velocity-resolved absorption spectra for co-propagating ($k_p=k$) and counter-propagating ($k_p=-k$) probes, respectively. The measured resonances of the two dressed branches follow the theoretical predictions $\Delta_p^\pm(v)=k_pv+\varepsilon_\pm(v)$, indicated by the black dashed curves. For the co-propagating probe, the GDS partially compensates the conventional Doppler shift, reducing the velocity dependence of the dressed-state resonances. Reversing the probe direction reverses the conventional Doppler shift while leaving the GDS unchanged, such that the two contributions reinforce each other and enhance the velocity dependence of the resonances. This directional asymmetry is directly reflected in the velocity-averaged spectra shown in the lower panels. The co-propagating probe exhibits a narrower absorption profile with a central EIT window, whereas the counter-propagating probe experiences substantially enhanced Doppler broadening. 

The directional dependence of EIT has long been recognized~\cite{Fleischhauer2005} and exploited to achieve optical isolation~\cite{Zhang2018}. Previous studies, however, have focused primarily on the direction-dependent two-photon detuning that governs the transparency resonance. Here, by resolving the contributions of individual velocity classes, we reveal how the GDS reshapes the entire absorption spectrum and elucidate the geometric role of atomic motion in the emergence of optical nonreciprocity. This geometric understanding provides a route to enhancing optical isolation by engineering the dressed-state Berry connection to achieve complete Doppler compensation in one propagation direction, as we demonstrate below in the spin-$1$ configuration.

The velocity-resolved absorption spectra also provide direct spectroscopic access to the dressed-state Berry connections. By extracting the local slopes of the two resonance branches we obtain $A_{\pm\pm}(v)$ according to Eq.~\eqref{slope}. Figure~\ref{fig:half}(d) shows the Berry connections extracted from the co-propagating spectra and normalized by $k$. The experimental results agree well with the theoretical predictions in Eq.~\eqref{eq:halfconnection} and Fig.~\ref{fig:concept}(d) (bottom panel). Both connections approach $k/2$ near zero effective detuning, while they progressively diverge toward $0$ and $k$ as the magnitude of the effective detuning increases. These measurements directly reveal how atomic motion modifies the dressed-state geometry and, consequently, the GDS.


The Berry connection can be engineered by tailoring the laser-dressing configuration and the spatial phases imprinted on the dressed states. In particular, a dressed-state geometry that maintains $A_{nn}(v)=k$ across the thermal velocity distribution would enable the GDS to completely compensate the conventional Doppler shift for a co-propagating probe with $k_p=k$. This geometric compensation condition provides a natural interpretation of the light-shift compensation proposed by Cohen-Tannoudji and coworkers~\cite{CohenTannoudji1978}, whose treatment of complete Doppler compensation assumes that both the Rabi frequency and the Zeeman splitting are large compared with the Doppler width. The geometric perspective, however, suggests an alternative strategy. Rather than relying on a large coupling strength to suppress the velocity dependence of the dressed-state composition, one can engineer a dressed branch whose Berry connection is intrinsically independent of atomic velocity.

\section{Spin-1 manifold: complete Doppler compensation}
\label{sec:spin-one}

\subsection{Dressed-state geometry and Doppler cancellation}

\begin{figure*}[!tbp]
\centering
\includegraphics[width=0.8\linewidth]{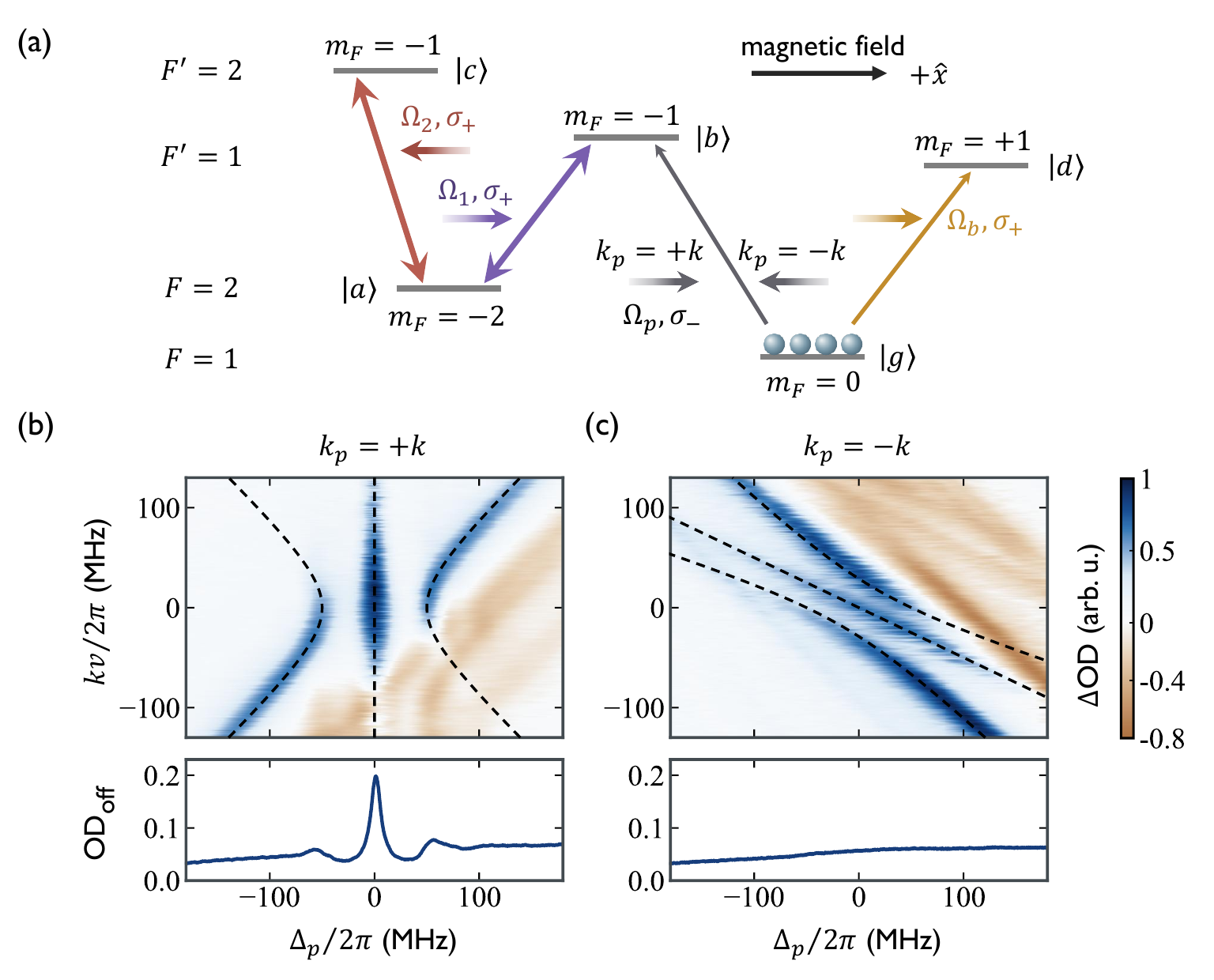}
\caption{\textbf{Geometric Doppler shifts in a thermal spin-$1$ system.}
(a) Experimental configuration and atomic level scheme. A longitudinal magnetic field of approximately $205~\mathrm{G}$ lifts the Zeeman degeneracy and defines the quantization axis. Two counter-propagating $\sigma^+$-polarized coupling fields drive the transitions from $|a\rangle$ ($m_F=-2$) to $|b\rangle$ and $|c\rangle$ (both with $m_F=-1$), with Rabi frequencies $\Omega_1$ and $\Omega_2$, respectively. A weak $\sigma^-$-polarized probe drives the $|g\rangle\leftrightarrow|b\rangle$ transition, while a $\sigma^+$-polarized pump drives the $|g\rangle\leftrightarrow|d\rangle$ transition for velocity-selective optical pumping. The arrows connecting the atomic levels represent the transitions driven by the two coupling fields (purple and red), the probe field (gray), and the pump field (orange), while the horizontal arrows of the corresponding colors indicate their propagation directions. The black arrow indicates the direction of the applied magnetic field, which defines the quantization axis. (b,c) Measured absorption spectra for co-propagating ($k_p=k$) and counter-propagating ($k_p=-k$) probes, respectively. The upper panels show the normalized velocity-resolved $\Delta \mathrm{OD}$, with black dashed lines indicating the predicted resonances of the three dressed branches. Positive and negative signals arise from the redistribution of atomic populations among the Zeeman sublevels by optical pumping. The lower panels show the corresponding ensemble OD$_\mathrm{off}$. Complete Doppler compensation in the middle branch gives rise to a narrow absorption resonance in (b), whereas reversing the probe direction restores and enhances Doppler broadening in (c). The Rabi frequencies are
$\Omega_1=\Omega_2=2\pi\times35$ MHz, $\Omega_p=2\pi \times 1.9$ MHz, and $\Omega_b=2\pi\times 1.6$ MHz. The coupling detuning is $\Delta=0$ and the vapor cell temperature is $45\,^\circ\mathrm{C}$.}
\label{fig:one}
\end{figure*}

The factor of $1/2$ in the GDS of Eq.~\eqref{gds} reflects the geometry of a spin-$1/2$ system, for which a complete rotation along the equator of the Bloch sphere yields a geometric phase of $\pi$. Extending this geometry to a resonantly dressed spin-$1$ system doubles the accumulated geometric phase to $2\pi$ in the probe-referenced gauge adopted here. The resulting GDS is therefore $-kv$ rather than $-kv/2$, suggesting a geometric route to complete compensation of the conventional Doppler shift for a co-propagating probe with $k_p=k$. More importantly, the symmetry of the spin-$1$ manifold gives rise to a middle dressed branch whose Berry connection remains fixed at $A_{00}(v)=k$, despite the velocity-dependent redistribution of its bare-state populations. This intrinsic property of the dressed-state geometry enables complete Doppler compensation for $k_p=k$ without requiring the Rabi frequency to exceed the Doppler width.

To realize an effective spin-$1$ manifold, we employ two counter-propagating coupling fields that drive the $|a\rangle\leftrightarrow|b\rangle$ and $|a\rangle\leftrightarrow|c\rangle$ transitions with Rabi frequencies $\Omega_1$ and $\Omega_2$ and opposite detunings $\Delta$ and $-\Delta$, respectively [Fig.~\ref{fig:one}(a)]. Here, $\Delta$ is defined as the bare $|a\rangle\leftrightarrow|b\rangle$ transition frequency minus the frequency of the first coupling field. For equal coupling strengths, $\Omega_1=\Omega_2=\Omega$, the velocity-dependent Hamiltonian in the ordered basis $(|b\rangle,|a\rangle,|c\rangle)$ becomes
\begin{equation}
\begin{aligned}
H_v&=\begin{pmatrix}
\Delta&\Omega&0\\
\Omega&-kv&\Omega\\
0&\Omega&-\Delta-2kv
\end{pmatrix}\\
&=-kv\,I+D(v)S_z+\sqrt{2}\Omega S_x,
\end{aligned}
\label{eq:spin-one-hamiltonian}
\end{equation}
where $D(v)=\Delta+kv$ is the effective detuning experienced by an atom moving with velocity $v$, and $S_x$ and $S_z$ are the dimensionless spin-$1$ matrices. Apart from the common frequency offset $-kv$, the Hamiltonian describes a spin-$1$ in an effective magnetic field $\mathbf{h}(v)=(\sqrt{2}\Omega,0,D(v))$, whose orientation depends on the atomic velocity.
The coupling and effective detuning set the direction of an effective field, with magnitude $R(v)=\sqrt{D(v)^2+2\Omega^2}$ and polar angle $\cos\theta_v=D(v)/R(v)$. The three dressed states $|u_m(v)\rangle$ have spin projections $m=0,\pm1$ along this field and eigenfrequencies
\begin{equation}
\varepsilon_m(v)=-kv+mR(v),\qquad m=0,\pm1.
\label{eq:spin-one-spectrum}
\end{equation}

We choose $|b\rangle$ as the phase reference, corresponding to a probe field addressing the $|g\rangle\leftrightarrow|b\rangle$ transition. The spatial phases imprinted by the two counter-propagating coupling fields are characterized by $\kappa_b=0$, $\kappa_a=k$, and $\kappa_c=2k$, yielding $K=k(I-S_z)$. For a dressed eigenstate $|u_m(v)\rangle$ with spin projection $m$ along the effective magnetic field, the expectation value of $S_z$ is $\langle S_z\rangle_m=m\cos\theta_v$, where $\theta_v$ is the polar angle of the effective field. The corresponding Berry connection is therefore
\begin{equation}
A_{mm}(v)=\langle u_m(v)|K|u_m(v)\rangle
=k(1-m\cos\theta_v).
\label{eq:spin-one-connection}
\end{equation}
Remarkably, for the middle branch with $m=0$, the Berry connection is independent of the orientation of the effective magnetic field and hence of the atomic velocity~\cite{Aharonov1987,Bouchiat1988}.
Consequently, despite the velocity-dependent redistribution of its bare-state populations, this branch maintains a constant Berry connection $A_{00}=k$.

The resulting GDS is directly reflected in the middle-branch eigenfrequency $\varepsilon_0(v)=-kv$. With the frequency origin adopted in Eq.~\eqref{eq:spin-one-hamiltonian}, the probe detuning from the bare $|g\rangle\leftrightarrow|b\rangle$ resonance is $\Delta_p^m(v)=k_pv+\varepsilon_m(v)-\Delta$. The resonance slope of the middle branch is therefore
\begin{equation}
\frac{d\Delta_p^0}{dv}=k_p-A_{00}=
\begin{cases}
0, & k_p=k,\\
-2k, & k_p=-k.
\end{cases}
\label{eq:middle-cancellation}
\end{equation}
For the co-propagating probe, the GDS exactly cancels the conventional Doppler shift, bringing all velocity classes into resonance at the same probe frequency without requiring the Rabi frequency to exceed the Doppler width~\cite{CohenTannoudji1978}. For the counter-propagating probe, the two contributions instead reinforce each other, doubling the Doppler slope relative to that of the bare transition. The same dressed branch thus exhibits either complete Doppler compensation or enhanced Doppler broadening, depending solely on the probe direction.

Unlike a two-level system, whose Hamiltonian can always be expressed in terms of spin-$1/2$ operators, a three-level system does not generally admit a spin-$1$ representation of the form $\mathbf{h}\cdot\mathbf{S}$. In particular, unequal coupling strengths ($\Omega_1\neq\Omega_2$) or deviations from the opposite-detuning condition break the effective spin-$1$ symmetry. Nevertheless, the general framework of the GDS remains valid. The dressed-state Berry connections and the corresponding GDS can be determined from the eigenstates or, equivalently, from the velocity dependence of the eigenenergies obtained by diagonalizing the velocity-dependent Hamiltonian.

\subsection{Velocity-resolved and ensemble spectroscopy}

To realize the spin-$1$ manifold, we apply a static magnetic field along the $\hat{x}$ direction to lift the Zeeman degeneracy of the rubidium atoms [Fig.~\ref{fig:one}(a)]. Two counter-propagating $\sigma^+$-polarized coupling fields drive the transitions from $|a\rangle=|5S_{1/2},F=2,m_F=-2\rangle$ to $|b\rangle=|5P_{1/2},F'=1,m_F=-1\rangle$ and $|c\rangle=|5P_{1/2},F'=2,m_F=-1\rangle$, respectively. A weak $\sigma^-$-polarized probe interrogates the $|g\rangle=|5S_{1/2},F=1,m_F=0\rangle\leftrightarrow|b\rangle$ transition. 

To employ VST, a $\sigma^+$-polarized pump with Rabi frequency $\Omega_b$ drives the transition between $|g\rangle$ and $|d\rangle=|5P_{1/2},F'=1,m_F=+1\rangle$, with the Zeeman shift taken into account when converting the pump detuning to atomic velocity. By scanning the pump frequency, we obtain the velocity-resolved absorption spectra shown in Figs.~\ref{fig:one}(b) and \ref{fig:one}(c). The differential spectra exhibit both positive and negative features because optical pumping redistributes the atomic populations among the Zeeman sublevels, leading to either enhanced or reduced probe absorption (see Supplemental Material~\cite{SM}). Despite the complexity introduced by optical pumping, the three characteristic resonance branches of the spin-$1$ manifold are clearly resolved.

For the co-propagating probe, the middle branch appears as a nearly vertical stripe extending across the scanned velocity range [Fig.~\ref{fig:one}(b)], in agreement with the theoretical prediction indicated by the black dashed line. The velocity independence of this resonance directly demonstrates the cancellation of the conventional Doppler shift by the GDS. Consequently, absorption from different velocity classes accumulates at the same probe frequency, giving rise to a narrow absorption peak in the ensemble spectrum shown below.

The two side branches, by contrast, exhibit only local Doppler compensation. According to Eq.~\eqref{eq:spin-one-connection}, their Berry connections satisfy $A_{\pm\pm}=k$ when $D(v_0)=0$, corresponding to $v_0=-\Delta/k$. For the resonant dressing considered here, this condition is satisfied at $v_0=0$. Away from this velocity, the Berry connections deviate from $k$, resulting in curved resonance trajectories and consequently broader and weaker absorption features on either side of the central peak. Increasing the coupling strength $\Omega$ reduces the curvature and extends the velocity range over which approximate Doppler compensation is achieved.

Reversing the probe direction fundamentally changes the absorption spectrum. The conventional and geometric Doppler contributions now reinforce each other, yielding a resonance slope of $-2k$ for the middle branch [Fig.~\ref{fig:one}(c)]. The absorption from different velocity classes is therefore distributed over a much broader frequency range, washing out the narrow spectral features observed in the co-propagating configuration.

The complete Doppler compensation of the middle branch also provides an opportunity to achieve subnatural spectral resolution. In the absence of residual inhomogeneous broadening, the linewidth is governed by the decoherence of the dressed-state transition rather than the thermal velocity distribution. At $\Omega/(2\pi)=10$ MHz, we measure a central absorption linewidth of 5.38 MHz (FWHM), slightly below the natural linewidth of the $^{87}$Rb D$_1$ transition, $\Gamma/(2\pi)\approx5.75$ MHz~\cite{Steck2025}. Although the middle-branch resonance frequency is independent of velocity, its excited-state population decreases with increasing $|v|$, leading to a reduced radiative decay rate. Different velocity classes thus contribute absorption profiles with different homogeneous linewidths but a common resonance frequency, allowing the ensemble linewidth to become subnatural. Related subnatural absorption resonances have been reported by Bason et al.~\cite{Bason2009}. In our experiment, the achievable linewidth is further limited by residual transverse Doppler broadening arising from imperfect probe--coupling alignment and by transit-time broadening (see Supplemental Material~\cite{SM}).

\section{Geometric optical nonreciprocity}
\label{sec:nonreciprocity}

For an individual moving atom, the conventional Doppler shift $k_pv$ gives rise to direction-dependent absorption. In a thermal atomic ensemble, however, this directional asymmetry vanishes upon averaging over the isotropic velocity distribution, resulting in identical absorption spectra for opposite probe directions. Laser dressing fundamentally changes this picture by introducing a geometric contribution to the Doppler response. With the dressing fields fixed, reversing the probe direction changes the sign of the conventional Doppler shift while leaving the dressed-state Berry connection unchanged. Consequently, the resonance slope changes from $k_p-A_{nn}(v)$ to $-k_p-A_{nn}(v)$. The same geometric contribution that suppresses Doppler broadening in one direction can therefore enhance it in the opposite direction. The resulting direction-dependent susceptibility manifests in both the absorptive and dispersive responses of the medium, leading to asymmetric optical transmission and group delay.

\subsection{Optical isolation}

\begin{figure}[!tbp]
\centering
\includegraphics[width=1\linewidth]{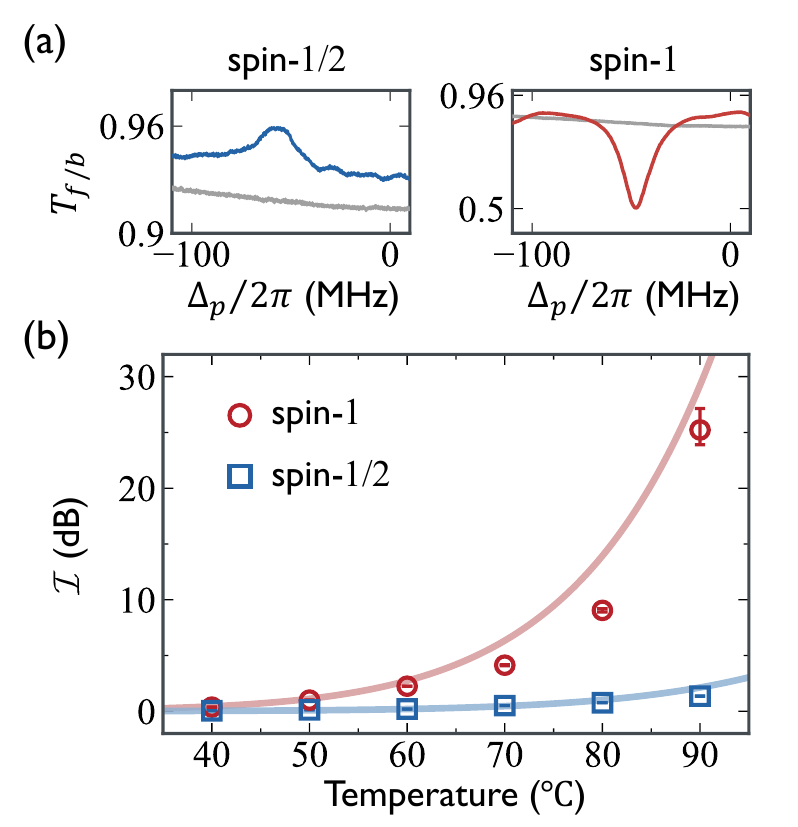}
\caption{\textbf{Geometric enhancement of optical isolation in thermal atoms.}
(a) Forward and backward probe transmission spectra $T_f$ and $T_b$ for the spin-$1/2$ (left) and spin-$1$ (right) configurations at a cell temperature of $60^\circ\mathrm{C}$. The colored curves represent forward propagation $T_f$, while the gray curves represent backward propagation $T_b$. The forward probe exhibits an EIT transparency window in the spin-$1/2$ system and a narrow Doppler-free absorption resonance in the spin-$1$ system. (b) Maximum isolation ratio $\mathcal{I}$ as a function of the vapor cell temperature. Red circles and blue squares denote experimental results for the spin-$1$ and spin-$1/2$ systems, respectively. For each configuration, forward and backward transmissions are averaged separately over five measurements, each evaluated at the detuning of maximum isolation. Error bars represent standard errors. Solid curves show numerical calculations at $\Delta_p=-\Delta$ (see Supplemental Material~\cite{SM} for details). The isolation ratio increases dramatically with temperature in the spin-$1$ system owing to complete geometric Doppler compensation, whereas it remains small in the spin-$1/2$ system. Both configurations are measured under identical experimental conditions, with the spin-1/2 system realized by blocking the counter-propagating coupling field in the spin-1 system. The applied magnetic field is 164 G, the coupling detuning is $\Delta = 2\pi \times 50\text{ MHz}$, and the Rabi frequencies are $\Omega_{1,2} = 2\pi \times 50\text{ MHz}$ (with $\Omega_2 = 0$ for spin-1/2) and $\Omega_p = 2\pi \times 1.9\text{ MHz}$. }
\label{fig:nonreciprocity}
\end{figure}

The transmission measurements are performed using the experimental configuration shown in Fig.~\ref{fig:one}(a). Both coupling fields are applied to realize the spin-$1$ system, while blocking the counter-propagating coupling field $\Omega_2$ reduces the dressed manifold to a spin-$1/2$ system. Figure~\ref{fig:nonreciprocity}(a) compares the forward and backward transmission spectra for the two configurations, with the forward direction defined by the propagation direction of the coupling field $\Omega_1$. In the forward direction, the spin-$1/2$ system exhibits an EIT transparency window, whereas the spin-$1$ system features a narrow Doppler-free absorption resonance. In the backward direction, by contrast, both configurations exhibit broadly distributed absorption, with the narrow spectral features largely washed out by the enhanced Doppler broadening.

We quantify the nonreciprocal transmission using the isolation ratio
\begin{equation}
\mathcal{I}=10|\log_{10}(T_{\mathrm{b}}/T_{\mathrm{f}})|,
\label{eq:spin-one-isolation}
\end{equation}
where $T_{\mathrm{f}}$ and $T_{\mathrm{b}}$ are the forward and backward intensity transmissions, respectively. The isolation ratio of the spin-$1$ system increases with temperature, reaching 25 dB at the highest measured temperature, whereas that of the spin-$1/2$ system remains below 2 dB throughout the measured temperature range [Fig.~\ref{fig:nonreciprocity}(b)]. Increasing the temperature primarily increases the atomic density, while also broadening the thermal velocity distribution. The markedly different temperature dependence of the isolation ratios in the spin-$1/2$ and spin-$1$ systems originates from their distinct dressed-state geometries. In the spin-$1/2$ system, the velocity-dependent Berry connections lead to partial Doppler compensation and a narrow EIT transparency window, rather than a concentrated absorption resonance. The resulting directional contrast in absorption is limited and benefits little from the increase in atomic density. In contrast, the constant Berry connection of the middle branch in the spin-$1$ manifold ensures complete Doppler compensation across the thermal velocity distribution. As the atomic density increases, the additional absorption is concentrated at a common resonance frequency in the forward direction, while remaining distributed over a broad frequency range in the backward direction. Consequently, increasing the temperature substantially enhances the isolation ratio in the spin-$1$ system, whereas that of the spin-$1/2$ system remains nearly unchanged. This striking difference demonstrates the advantage of engineering a velocity-independent Berry connection for achieving high optical isolation in thermal atomic media.

\begin{figure*}[!tbp]
\centering
\includegraphics[width=0.7\linewidth]{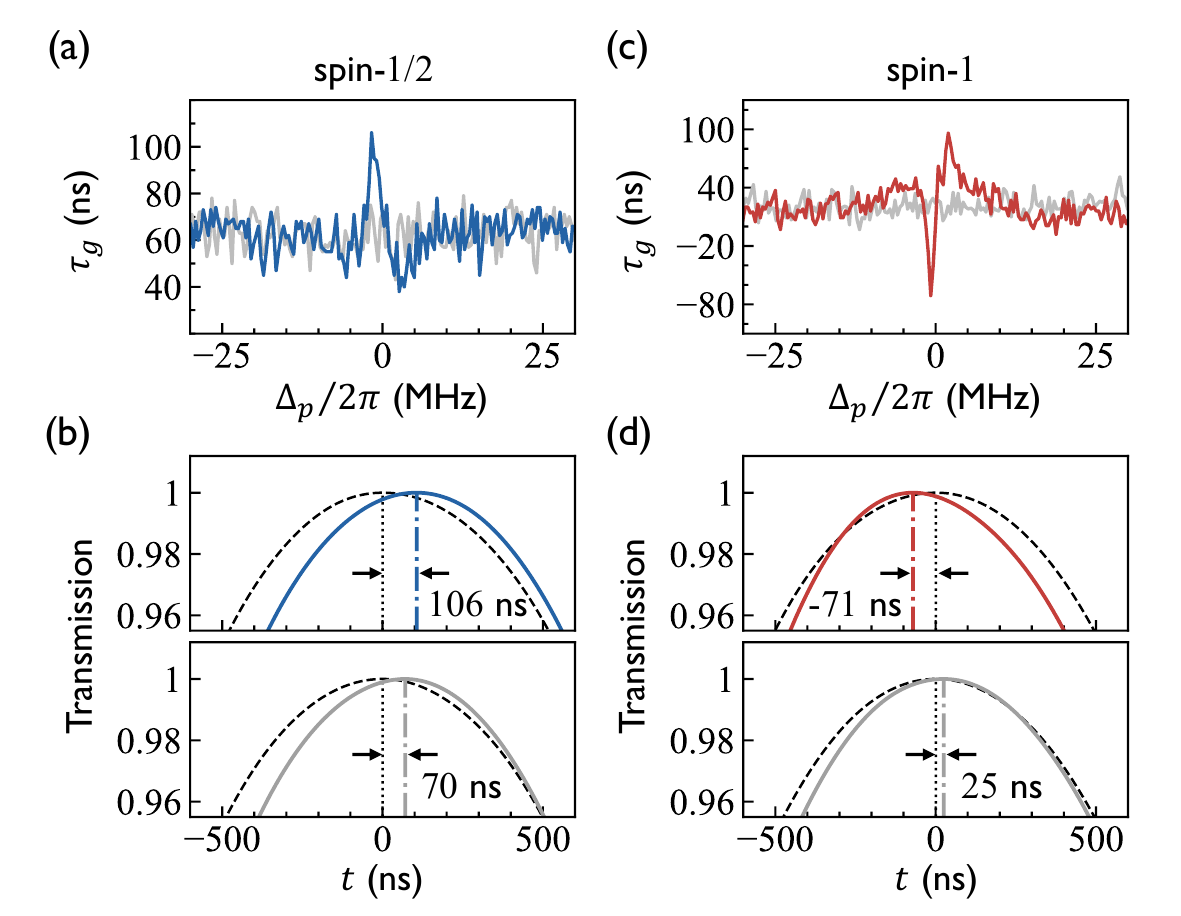}
\caption{\textbf{Direction-dependent slow and fast light in laser-dressed thermal atoms.}
(a,c) Measured group delay $\tau_g$ as a function of the probe detuning for the spin-$1/2$ and spin-$1$ configurations, respectively. Blue and red curves denote forward propagation in the respective configurations, while gray curves denote backward propagation. The forward probe experiences enhanced slow light near the EIT transparency resonance in the spin-$1/2$ system and fast light near the Doppler-free absorption resonance in the spin-$1$ system. (b,d) Normalized temporal waveforms of the intensity-modulated probe at the respective forward resonances ($\Delta_p=0$), measured for forward (top) and backward (bottom) propagation. Black dashed curves represent the reference signals bypassing the vapor cell. Vertical dotted and dash-dotted lines mark the peaks of the reference and transmitted signals, respectively. The spin-$1/2$ system exhibits forward and backward delays of 106 ns and 70 ns, respectively, whereas the spin-$1$ system exhibits a forward advance of 71 ns and a backward delay of 25 ns. Forward propagation is defined as the probe propagating along the coupling field driving the $|a\rangle\leftrightarrow|c\rangle$ transition. The coupling Rabi frequency is $\Omega=2\pi\times4.5$ MHz in (a,b) and $\Omega=2\pi\times13$ MHz in (c,d). The unmodulated probe Rabi frequency is $\Omega_p=2\pi\times 1.8$ MHz. The coupling detuning is $\Delta=0$, and the cell temperature is $48\,^\circ\mathrm{C}$.}
\label{fig:delay}
\end{figure*}

\subsection{Direction-dependent group delay}
\label{sec:delay}

The direction-dependent absorption is accompanied by a corresponding dispersive response, which manifests as a direction-dependent group delay of a modulated probe. To investigate this response, we employ a separate 5-cm-long rubidium vapor cell without an applied magnetic field. Two counter-propagating, horizontally polarized coupling fields drive the transitions from $|a\rangle=|5S_{1/2},F=2\rangle$ to $|b\rangle=|5P_{1/2},F'=1\rangle$ and $|c\rangle=|5P_{1/2},F'=2\rangle$, respectively. A vertically polarized probe interrogates the $|g\rangle=|5S_{1/2},F=1\rangle\leftrightarrow|c\rangle$ transition, {with $\Delta_p$ defined relative to this bare transition.} The spin-$1/2$ configuration is realized by applying only the coupling field that drives the $|a\rangle\leftrightarrow|c\rangle$ transition. Introducing the second coupling field on the $|a\rangle\leftrightarrow|b\rangle$ transition extends the dressed manifold to an effective spin-$1$ system.

The probe intensity is sinusoidally modulated at 200 kHz, and the transmitted signal is compared with a reference beam that bypasses the vapor cell. The delay or advance is extracted from the temporal displacement of the transmitted modulation peaks relative to those of the reference signal. When the modulation frequency is small compared with the spectral width of the resonance and the modulation sidebands experience negligible differential attenuation, this temporal displacement approximates the group delay. By scanning the probe frequency, we obtain the group-delay spectra shown in Figs.~\ref{fig:delay}(a) and \ref{fig:delay}(c) (see Supplemental Material~\cite{SM}).

In the spin-$1/2$ configuration, partial compensation of the conventional Doppler shift by the GDS facilitates the formation of a narrow EIT transparency window for the forward probe. The steep normal dispersion associated with this transparency window gives rise to a pronounced slow-light effect [Fig.~\ref{fig:delay}(a)]. Reversing the probe direction enhances Doppler broadening, weakening the steep dispersion and consequently reducing the group delay. At the forward EIT resonance, the time-domain waveforms in Fig.~\ref{fig:delay}(b) yield positive group delays of 106 ns and 70 ns for the forward and backward probes, respectively, at the same probe frequency.

The spin-$1$ configuration exhibits a qualitatively different dispersive response. Rather than facilitating transparency, the velocity-independent Berry connection of the middle branch enables complete Doppler compensation, concentrating absorption from different velocity classes at a common resonance frequency. The narrow absorption resonance is accompanied by steep anomalous dispersion, giving rise to a fast-light effect manifested as a negative group delay [Fig.~\ref{fig:delay}(c)]. Reversing the probe direction restores and enhances Doppler broadening, suppressing the narrow absorption resonance and its associated anomalous dispersion. At the forward absorption maximum, the time-domain waveforms in Fig.~\ref{fig:delay}(d) reveal a forward advance of 71 ns, in contrast to a backward delay of 25 ns at the same probe frequency.

The contrasting slow- and fast-light responses of the two spin configurations demonstrate that engineering the dressed-state Berry connection provides a means of controlling both the absorptive and dispersive properties of thermal atomic media. By extending the dressed-state geometry from spin-$1/2$ to spin-$1$, we replace partial Doppler compensation with complete compensation in the middle branch, transforming the forward optical response from an EIT transparency window with normal dispersion to a Doppler-free absorption resonance with anomalous dispersion. This geometric control of the Doppler response thus enables not only enhanced optical isolation but also directional control over the sign and magnitude of the group delay.

\section{Conclusion and Discussion}
\label{sec:conclusion and discussion}

We have demonstrated the GDS in laser-dressed thermal atoms, establishing a connection between the velocity dependence of optical resonances and the geometric gauge potentials that govern dressed-band dynamics in cold atoms. Through velocity-resolved spectroscopy, we extract the dressed-state Berry connections from the resonance slopes and resolve their dependence on atomic velocity. Whereas the Berry connections of the spin-$1/2$ branches vary with velocity, the symmetric spin-$1$ manifold supports a middle branch with a constant Berry connection despite the redistribution of its bare-state populations. This geometric property enables complete Doppler compensation across the thermal velocity distribution without requiring the coupling strength to exceed the Doppler width. Reversing the probe direction converts Doppler compensation into enhanced broadening, giving rise to pronounced optical nonreciprocity in both the absorptive and dispersive responses.

The GDS provides a unified geometric interpretation of several established approaches to Doppler narrowing. Compensation by velocity-dependent light shifts~\cite{CohenTannoudji1978,Reynaud1979,Reynaud1982} and detuning-dependent narrowing of dressed resonances~\cite{Vemuri1996,Zhu1996} can be understood in terms of the Berry connection entering the resonance slope. When the initial state is also dressed, the resonance slope becomes $k_p-(A_{nn}-A_{gg})$ in the probe-referenced gauge. An auxiliary dressing field can therefore engineer the Berry connection of the initial state such that the relative Berry connection compensates the conventional Doppler contribution, providing a geometric interpretation of absorption recovery in dressed thermal atoms~\cite{Lahad2019}. Similarly, the velocity-independent Berry connection of the spin-$1$ middle branch offers a geometric perspective on the Doppler-free absorption resonances reported in earlier four-level atomic systems~\cite{Ye2002,Bason2009}.

The progression from spin-$1/2$ to spin-$1$ naturally suggests extending geometric Doppler engineering to higher-spin manifolds. By coupling additional internal states with appropriately designed coupling strengths, one can realize effective spin-$j$ Hamiltonians. When the recoil-momentum offsets of the bare states vary linearly with their spin projections, the Berry connection is determined by their population-weighted average. For integer-spin manifolds, the vanishing mean spin of the $m=0$ branch ensures that this average remains unchanged as the effective magnetic field changes orientation. Matching the resulting constant Berry connection to the probe wave vector would enable complete Doppler compensation in a broader class of multilevel systems. Furthermore, the velocity-dependent redistribution of bare-state populations can modify the decay rates of the dressed states. In the presence of state-dependent loss, the resulting momentum dependence of the imaginary part of the dressed-state energy opens a route toward exploring imaginary gauge potentials in thermal atoms~\cite{Tao2026}. 

Although we have focused on one-dimensional dressing configurations, the GDS is intrinsically associated with the vector nature of the Berry connection. When the coupling fields propagate along different spatial directions, the dressed states acquire spatial phase gradients in multiple dimensions, giving rise to a vector Berry connection $\bm{A}_{nn}=i\langle\psi_n|\bm{\nabla}\psi_n\rangle$. The GDS is then determined by the projection of the Berry connection onto the atomic velocity, $\delta_n=-\bm{A}_{nn}\cdot\bm{v}$, in the adiabatic limit. More generally, for plane-wave dressing configurations with removable spatial phases, the velocity-dependent Berry connection determines the gradient of the probe resonance frequency in velocity space,
\begin{equation}
\bm{\nabla}_{\bm{v}}\Delta_{p}^n=\bm{k}_p-\bm{A}_{nn}(\bm{v}).
\end{equation}
The vector $\bm{k}_p-\bm{A}_{nn}(\bm{v})$ thus defines an effective Doppler wave vector, whose magnitude and orientation can be controlled through the geometry of the coupling fields and the internal-state composition of the dressed states. This opens the possibility of suppressing the Doppler sensitivity along selected spatial directions while retaining or even enhancing it along others. In particular, complete Doppler compensation in a multidimensional thermal velocity distribution can be achieved by engineering a dressed branch with a velocity-independent Berry connection satisfying $\bm{A}_{nn}=\bm{k}_p$. Such multidimensional geometric Doppler engineering provides additional degrees of freedom for controlling the angular dependence of optical absorption and dispersion in thermal atomic media, extending the directional nonreciprocity demonstrated here to more general propagation geometries.

Beyond the spatially uniform Berry connections generated by plane-wave dressing, spatially structured dressing fields offer additional degrees of freedom for geometric Doppler engineering. Spatial variations in both the amplitudes and phases of the dressing fields can produce a nonuniform Berry connection $A_{nn}(x)$. For an atom adiabatically following a dressed state through a periodic structure, the geometric phase accumulated over one spatial period, $\gamma_n=\oint A_{nn}(x)\,dx$, gives rise to a cycle-averaged GDS of $-\gamma_n/T$, where $T$ is the traversal time. The periodic evolution generates a ladder of Floquet sidebands separated by $2\pi/T$~\cite{GomezLeon2013}. The accumulated geometric phase determines the offset of this spectral ladder relative to the mean dynamical frequency, modulo the sideband spacing. A closely related manifestation arises in momentum-space superradiance lattices, where the offsets of Wannier--Stark ladders encode the Zak phases of the energy bands~\cite{Wang2015,Mao2022,Liu2025}.

An interesting extension of the present framework concerns closed-loop coupling configurations, in which the optical phases accumulated around a coupling loop constitute a gauge-invariant phase. When the wave-vector matching condition around the loop is violated \cite{Li2009}, the spatial dependence of the internal Hamiltonian can no longer be eliminated through the unitary transformation in Eq.~\eqref{eq:gds-spatial}. Consequently, both the dressed-state eigenenergies and Berry connections can become position dependent. For an atom moving with velocity $\bm{v}$, the spatially varying loop phase introduces an effective temporal modulation with frequency $\Delta\bm{k}\cdot\bm{v}$, where $\Delta\bm{k}$ is the wave-vector mismatch around the loop. In the adiabatic regime, the GDS is accompanied by a spatial modulation of the dynamical phase, whereas beyond the adiabatic regime, atomic motion can induce Floquet dynamics within the dressed manifold. Such configurations provide opportunities to explore the interplay between GDS, synthetic magnetic fluxes in internal-state space, and motion-induced Floquet engineering in thermal atomic ensembles.

The GDS framework can be further extended to non-Abelian gauge potentials. In a degenerate dressed manifold, atomic motion induces geometric evolution through the matrix-valued Berry connection $\mathbf{A}(\mathbf{r})$, whose off-diagonal elements couple the local dressed states~\cite{Ruseckas2005,Wilczek1984}. Unlike Abelian gauge potentials, the spatial components of a non-Abelian connection need not commute. For adiabatic motion along a closed path $C$, the geometric evolution is governed by the Wilson loop operator $\mathcal{P}\exp[i\oint_C\mathbf{A}(\mathbf{r})\cdot d\mathbf{r}]$, whose eigenphases determine the corresponding geometric quasienergy shifts. The noncommutativity of Wilson loop operators associated with different paths can lead to geometric evolution that depends on the order in which the paths are traversed. A tripod configuration supporting two degenerate dark states provides a natural platform for exploring such non-Abelian geometric effects~\cite{Ruseckas2005}. With suitably engineered dressing fields, the matrix-valued GDS could give rise to a Dirac cone in two-dimensional velocity space (see Supplemental Material~\cite{SM}), analogous to the Dirac structures observed in photonic non-Abelian lattices~\cite{Cheng2025}.

These perspectives establish laser-dressed thermal atoms as a spectroscopic platform for exploring geometric gauge potentials beyond the recoil-scale regime. By converting geometric phase accumulation into measurable frequency shifts, the GDS connects synthetic gauge fields with precision spectroscopy, nonreciprocal optics, and the engineering of light propagation in room-temperature quantum media.

\section*{Acknowledgments}
This work was supported by the National Natural Science Foundation of China (Grant Nos. 12325412, 12434020, 12404573, and 12374335), the National Key Research and Development Program of China (Grant No. 2024YFA1408900), the Natural Science Foundation of Zhejiang Province (Grants No. LZ26A040001, LZ24A040001 and No. R25A040015), the Fundamental Research Funds for the Central Universities (Grant No. 2024FZZX02-01-02), the Innovation Program for Quantum Science and Technology (Grant No. 2021ZD0303200) and “Pioneer” and “Leading Goose” R\&D Program of Zhejiang (Grant No. 2025C01028).

\section*{Data availability}
The data that support the findings of this study are available from the corresponding authors upon reasonable request.

\end{document}